%% file: main.tex
\documentclass[rapid]{JFM-FLM_Au}
\usepackage{amsmath,etoolbox}
\usepackage[mathlines]{lineno}

\hypersetup{hidelinks,pdfauthor={Andrei A. Osiptsov},pdftitle={Low-Reynolds-number drag on a sphere to cubic order}}
\makeatletter
\patchcmd{\@maketitle}{(Received xx; revised xx; accepted xx)}{}{}{}
\patchcmd{\@underjournal}{for publication in}{in}{}{}
\def\ps@jfmfirst{\ps@plain
  \def\@oddhead{\@underjournal\hfil}\let\@evenhead\@oddhead}
\makeatother
\DeclareMathOperator{\Li}{Li}
\DeclareMathOperator{\Log}{Log}
\newcommand{\sphdiff}{\,\mathrm{d}}
\newcommand{\sphlap}{\Delta_5}
\newcommand{\sphproj}{\Pi}
\lefttitle{A. A. Osiptsov}
\righttitle{Pure cubic correction to sphere drag}
\title{Low-Reynolds-number drag on a sphere\\to cubic order}
\author{Andrei A. Osiptsov}

\affiliation{Multiphase Systems Lab, Petroleum Center, Skolkovo Institute of Science and Technology, Moscow, Russia}

\corresau{Andrei A. Osiptsov, \href{mailto:a.osiptsov@skoltech.ru}{a.osiptsov@skoltech.ru}}
\AtBeginDocument{\setlength{\abovedisplayskip}{4.5pt plus 1pt minus 1pt}%
\setlength{\belowdisplayskip}{4.5pt plus 1pt minus 1pt}}
\begin{document}
\maketitle
\pagestyle{plain}\thispagestyle{jfmfirst}
\setlength{\jot}{2pt}
\begin{abstract}
For steady flow past a rigid sphere, we determine the non-logarithmic cubic coefficient $c_3$ in the small-Reynolds-number expansion of the drag relative to the Stokes force; to our knowledge, this coefficient has remained analytically undetermined since 1969. At order $R^3$, where $R$ is based on the radius, each of the first two Oseen disturbances convects the vorticity of the other. Of the third Oseen disturbance, only the uniform stream to which the inner motion must be matched is needed for the drag. Green's identity gives this velocity without our having to calculate the third Oseen disturbance throughout the fluid. The adjoint fundamental solution weights the contribution from each point of the outer region, including the wake. A second application of the identity leaves a radial integral involving the second-order vorticity. We obtain
\[
 c_3=-\frac{669}{1120}+\frac{27}{64}\ln 2+\frac{27}{80}\gamma_E+2\Gamma,
\]
where $\gamma_E$ is the Euler--Mascheroni constant and $\Gamma=4.28826253743\ldots\times10^{-4}$ is the remaining contribution of the outer flow. We evaluate $\Gamma$ in closed explicit analytical form in terms of logarithms, dilogarithms and trilogarithms of algebraic arguments. Comparison with direct numerical solutions of the Navier--Stokes equations shows that the cubic sum is closer to the computed drag than any shorter sum up to $R\simeq0.2883$. Without $c_3R^3$ the corresponding limit is $R\simeq0.2350$.
\end{abstract}

\section{The problem and the method of solution}
A uniform stream of speed $U$ flows past a fixed sphere of radius $a$. The steady axisymmetric motion of the incompressible Newtonian fluid is governed by
\begin{equation}
 (\boldsymbol u\boldsymbol\cdot\nabla)\boldsymbol u=-\nabla p+\nu\nabla^2\boldsymbol u,
 \qquad \nabla\boldsymbol\cdot\boldsymbol u=0 .
 \label{eq:motion}
\end{equation}
Here $p$ is the kinematic pressure and $\nu$ the kinematic viscosity. Following \citet[\S3]{pp}, we take polar coordinates $(ar,\theta,\phi)$ with $\theta=0$ downstream. Put $R=Ua/\nu$, $\mu_\theta=\cos\theta$ and $q=1-\mu_\theta^2$. The stream function $Ua^2\psi$ gives
\begin{equation}
u_r/U=-\psi_{\mu_\theta}/r^2,\quad u_\theta/U=-\psi_r/(r\sin\theta). 
\end{equation}
Eliminating $p$ gives
\begin{align}
 D_r^4\psi&=\frac{R}{r^2}\left\{
 \frac{\partial(\psi,D_r^2\psi)}{\partial(r,\mu_\theta)}
       +2(D_r^2\psi)L_r\psi\right\}, \label{eq:PP}\\
 D_r^2&=\partial_r^2+\frac{q}{r^2}\partial_{\mu_\theta}^2,\qquad
 L_r=\frac{\mu_\theta}{q}\partial_r+\frac1r\partial_{\mu_\theta},\qquad D_r^4=(D_r^2)^2 .
\end{align}
At $r=1$, $\psi=\psi_r=0$. The velocity is regular on the axis and uniform at infinity. With $\mu$ the dynamic viscosity, the drag in units of the Stokes force is
\begin{equation}
 d=\frac{D}{6\pi\mu Ua}=1+\frac38R+\frac9{40}R^2\ln R
       +c_2R^2+\frac{27}{80}R^3\ln R+c_3R^3+o(R^3). \label{eq:drag}
\end{equation}
\begin{figure}
\centering\includegraphics[width=.97\linewidth]{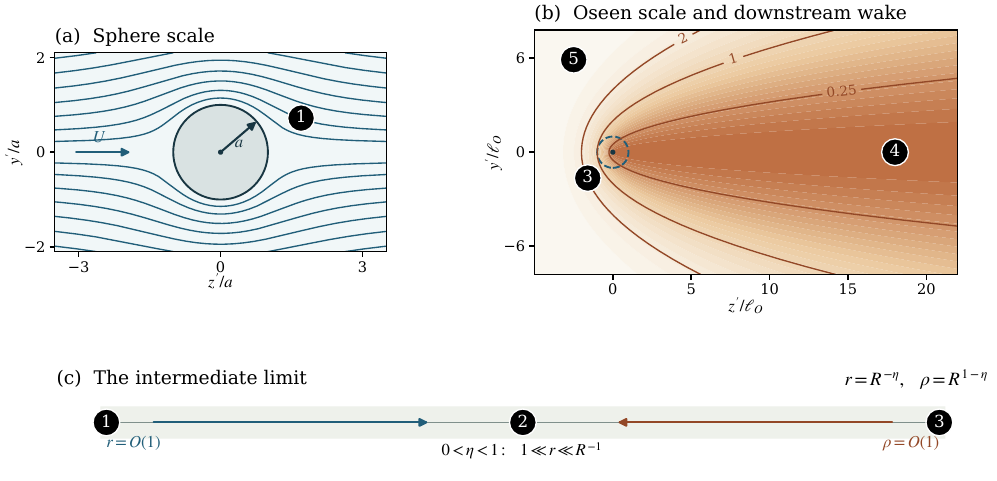}
\caption{($a$) Stokes streamlines near the sphere (\textbf{1}). ($b$) Oseen region (\textbf{3}), with $\rho=1$ shown dashed. Shading represents $e^{-\xi}$ and contours are labelled by $\xi=\rho(1-\mu_\theta)/2$. Far downstream $\xi=O(1)$ in the wake (\textbf{4}), where $\theta=O(\rho^{-1/2})$, and $\xi\gg1$ outside it (\textbf{5}). ($c$) The common disturbance $-3/(4r)$ in the overlap (\textbf{2}).}
\label{fig:regions}
\end{figure}
\citet{pp} found the term in $R^2\ln R$ and \citet[equation (6.9)]{cbp} that in $R^3\ln R$, together with $c_2=(9/40)[\gamma_E+(5/3)\ln 2-323/360]$. By Fourier transformation \citet{oe} independently found $c_2=0.1879$. For an approximation at finite $R$ see \citet[equation (172)]{vg}.

The omission of the non-logarithmic term of order $R^3$ led \citet[Note~10]{vd} to question the validity of the preceding logarithmic term, in view of the restriction on matching imposed by \citet{fraenkel}. \citet[\S\,4.2]{lo} subsequently confirmed the coefficient $27/80$ of $R^3\ln R$, while observing that the term of order $R^3$ in the outer expansion was believed to be extremely difficult to calculate. We shall see that the drag can be determined to this order without calculating the third-order outer field in full.

The drag is the resultant of the pressure and viscous stresses at the sphere. How much of the motion far from the sphere need we know to calculate this resultant? For $c_3$ we need only the constant term in the angular mean of the third Oseen disturbance near the origin. We shall use Green's identity first to determine this constant from the interaction of the first two disturbances, and again to express the remaining integral in terms of vorticity. Fourier transformation then permits its evaluation in closed form.

\section{The Stokes and Oseen expansions}

At a distance $\ell=ar$ from the centre, convection and viscous diffusion are in the ratio $O(Rr)$ and are comparable at $\ell_O=\nu/U$ (figure~\ref{fig:regions}). At fixed $r$, $D_r^4\psi_0=0$ and the successive corrections are $R\psi_1$, $R^2\ln R\,\psi_{2L}$, $R^2\psi_2$, $R^3\ln R\,\psi_{3L}$ and $R^3\psi_3$. The substitution
\begin{equation}
 \rho=Rr=\ell/\ell_O,\qquad \Psi=R^2\psi,\qquad
 h=\frac{\psi}{r^2q}=\frac{\Psi}{\rho^2q}=H \label{eq:change}
\end{equation}
removes $R$ from (\ref{eq:PP}). We write $h$ at fixed $r$ and $H$ at fixed $\rho$. The first outer logarithmic term is $R^3\ln R\,H_{3L}$. We have $\psi_0=q(r^2-3r/2+1/(2r))/2$ and $\Psi_0=\rho^2q/2$. On putting $\ell=aR^{-\eta}$ with $0<\eta<1$ fixed \citep{vd}, both $a/\ell$ and $\ell/\ell_O$ tend to zero. The common disturbance is an intermediate asymptotic form in the sense of \citet{bb}, since
\begin{equation}
 h_0-\frac12=-\frac{3}{4r}+\frac{1}{4r^3},\qquad
 RH_1=-\frac{3}{4r}+\frac{3R}{16}(1-\mu_\theta)+O(R^2r).
 \label{eq:overlap}
\end{equation}
The latter expansion follows from (\ref{eq:green}). The relative errors in retaining $-3/(4r)$ are $O(r^{-2})$ and $O(Rr)$ respectively. This common term fixes the strength of the Oseen point force.

\section{The force on the sphere at order \texorpdfstring{$R^3$}{R cubed}}
Only the first harmonic of the stream function contributes to the drag. To isolate it, put $C_j=P'_{j+1}=C_j^{3/2}$, where $P_n$ is the Legendre polynomial. Then $qC_j=-(j+1)(j+2)Q_{j+1}$ in the notation $Q_n(\mu_\theta)=\int_{-1}^{\mu_\theta}P_n(t)\sphdiff t$ of \citet{pp}. Thus the $Q_1$ term corresponds to the mean $\Pi_0h$, where $\Pi_j h=\int_{-1}^1q C_jh\,\mathrm d\mu_\theta/\int_{-1}^1q C_j^2\,\mathrm d\mu_\theta$.
Let $z=r\mu_\theta$ and $s=r\sin\theta$. Substitution of $\psi=s^2h$ in (\ref{eq:PP}) gives
\begin{align}
 \sphlap^2 h &=R B(h,h),\qquad \sphlap=\partial_z^2+\partial_s^2+3s^{-1}\partial_s,\label{eq:inner}\\
 B(h,k)&=(2h+s h_s)\partial_z\sphlap k-s h_z\partial_s\sphlap k.\label{eq:B}
\end{align}
Here $\sphlap$ is the Laplacian with four transverse dimensions. The axial and transverse velocities in units of $U$ are $2h+sh_s$ and $-sh_z$, and $-s\sphlap h$ is the azimuthal vorticity in units of $U/a$. At $r=1$, $h=h_r=0$. Put $f=r^2\Pi_0h$. The first harmonic of wall shear is $-f''(1)\sin\theta$ and that of pressure, by tangential momentum balance, is $\mu_\theta f'''(1)$, both in units of $\mu U/a$. Their integrals give
\begin{equation}
 d_\tau=\frac49 f''(1),\qquad d_p=-\frac29 f'''(1),\qquad d=d_\tau+d_p .
 \label{eq:traction}
\end{equation}
This is equation (6.8) of \citet{cbp} with $\Phi_1=-2f$. For $h_0=\psi_0/(r^2q)$ it gives $d=1$.
Let $h_i$ multiply $R^i$ without a logarithm. On the $j$th coefficient of $r^2h$ each Laplacian acts as $\mathcal L_j=\partial_r^2-(j+1)(j+2)/r^2$. At third order the required mean is $\sphproj_0[B(h_0,h_2)+B(h_1,h_1)+B(h_2,h_0)]$. By symmetry and orthogonality this involves only $h_1=(3/8)h_0+C_1u_1/r^2$ and the term $C_1u_2/r^2$ of $h_2$, where
\begin{align}
 u_1&=-\frac{r^2}{16}+\frac{3r}{32}-\frac{1}{32}+\frac{1}{32r}-\frac{1}{32r^2},\\
 u_2&=\frac{r^3}{48}-\frac{3r^2}{64}+\frac{9r}{128}-\frac{29}{384}+\frac{3}{128r}+\frac{1}{128r^2}.
\end{align}
These solutions of the radial equations with no slip agree with the $Q_2$ terms of \citet[equations (3.3), (3.5)]{cbp}. The $C_1$ part of the term in $\rho$ in $H_1$ fixes the coefficient $1/48$. The $Q_3$ term discussed by \citet[p.~903, note~16]{vg} drops out. Hence for $f_3=r^2\sphproj_0 h_3$, (\ref{eq:inner}) gives
\begin{equation}
 \mathcal L_0^2 f_3=\frac9{20r}-\frac{243}{320r^2}+\frac{279}{1280r^4}
       +\frac{243}{320r^5}-\frac{1233}{1280r^6}+\frac{189}{640r^7}.
 \label{eq:rad}
\end{equation}
Since $\mathcal L_0^2r^k=(k+1)(k-1)(k-2)(k-4)r^{k-4}$, differentiation in $k$ gives the logarithmic terms at the simple roots. The term $\rho^2(1-\mu_\theta)^3/256$ in $H_1$ fixes the coefficient of $r^4$ at $1/160$, since $\sphproj_0(1-\mu_\theta)^3=8/5$. Imposing no slip gives
\begin{align}
 f_3={}&K_3\left(r^2-\frac{3r}{2}+\frac{1}{2r}\right)+\frac{r^4}{160}-\frac{9r^3}{160}+\frac{81}{640}r^2\ln r \nonumber\\
 &+\frac{2777r}{51200}-\frac{279}{10240}+\frac{1809-1296\ln r}{51200r}-\frac{137}{10240r^2}+\frac{27}{25600r^3}.\label{eq:f3}
\end{align}
Since $\mathcal L_0^2r^{-2}=72r^{-6}$, the forcing in (\ref{eq:rad}) fixes the coefficient of $r^{-2}$ at $-137/10240$. Equation (3.7) of \citet{cbp} gives $3/10240$ in this normalisation ($c_6=-1/18$, $\Phi_1=-2f$).
From (\ref{eq:traction}) we now obtain
\begin{equation}
 c_3=2K_3+\frac{1591}{12800},\qquad c_2=2K_2+\frac{199}{1600}, \label{eq:wall}
\end{equation}
where $K_i$ is the constant term in $\Pi_0 h_i$ at large $r$. The term in $K_3$ in (\ref{eq:f3}) represents Stokes flow past the sphere in a uniform stream of velocity $2K_3$ in units of $U$. It satisfies both conditions at the sphere for any $K_3$. At second order $\mathcal L_0^2 f_2=r^2\Pi_0[B(h_0,h_1)+B(h_1,h_0)]$ gives $f_2=r^2\Pi_0h_2$ as
\begin{align*}
 f_2={}&K_2\!\left(r^2-\frac{3r}{2}+\frac{1}{2r}\right)-\frac{3r^3}{80}
 +\frac{9r^2}{80}\ln r+\frac{153r}{6400}+\frac{9}{1280}\\
 &+\frac{81-144\ln r}{6400r}-\frac{9}{1280r^2}+\frac{3}{3200r^3}.
\end{align*}
Thus $d_{\tau,2}=4K_2/3+31/400$ and $d_{p,2}=2K_2/3+3/64$. The combination $d_\tau-2d/3$ eliminates both $K_i$ and the logarithmic terms, whose first harmonics are proportional to the Stokes solution. In agreement at order $R^2$ with \citet[equations (27)--(30)]{oe}, we find
\begin{equation}
 d_\tau-\frac23 d=-\frac{13}{2400}R^2+\frac{83}{19200}R^3+o(R^3).
 \label{eq:split}
\end{equation}

\section{Determination of the uniform stream by matching}
\subsection{The interaction of the first two Oseen disturbances}
Put $z=\rho\mu_\theta$, $s=\rho\sin\theta$ and $H=1/2+RH_1+R^2H_2+\cdots$. Convection by the uniform stream gives the term $-\partial_z\sphlap$ in the Oseen operator $\mathcal L$. Its fundamental solution $G$ and the first two disturbances are
\begin{align}
 \mathcal L&=(\sphlap-\partial_z)\sphlap,\qquad
 G(x)=\frac{V((\rho-z)/2)}{16\pi^2\rho},\qquad V(\xi)=\frac{1-e^{-\xi}}{\xi},\quad V(0)=1,\label{eq:green}\\
 H_1&=-12\pi^2G,\qquad S=B(H_1,H_1),\qquad H_2=\frac38H_1+C,\qquad C=G*S.\label{eq:fields}
\end{align}
Here $|x|=\rho$ in five dimensions and $*$ denotes convolution with spherical principal value at the origin. The term $(3/8)H_1$ allows for the change in the point force. The remainder $C$ arises from convection of the first disturbance's vorticity by its own velocity. Its leading singularity is $9\mu_\theta/(32\rho)$, since $S\sim27\mu_\theta/(4\rho^5)$ and $\sphlap^2(\mu_\theta/\rho)=24\mu_\theta/\rho^5$.

Away from the origin, $\mathcal LH_3=S_3=B(H_1,H_2)+B(H_2,H_1)$. The two terms arise because convection is quadratic. By (\ref{eq:B}), the velocity associated with $H_1$ convects $\sphlap H_2$, the negative of the azimuthal vorticity of the second disturbance divided by $s$. The roles of $H_1$ and $H_2$ are interchanged in the other term. Thus $S_3=(3/4)S+T$, where $T=B(H_1,C)+B(C,H_1)$ requires $C$ throughout the Oseen region, including the wake.

\subsection{First application of Green's identity}
Since $\ln\rho=\ln r+\ln R$, matching identifies $K_3$ with the constant term in $\Pi_0H_3$ at small $\rho$. We want the effect at the origin of a source at $x$, for which the weight is $G(-x)$. The adjoint $\mathcal L^\dagger=\sphlap(\sphlap+\partial_z)$ reverses the direction of convection. Thus by (\ref{eq:fields}) its fundamental solution is simply the first disturbance reflected in the equatorial plane and divided by $-12\pi^2$. Put
\begin{equation}
 I_3=\lim_{\epsilon\downarrow0}\left(\int_{|x|>\epsilon}G(-x)S_3(x)\sphdiff^5x
                       -\frac{81}{640}\ln\epsilon\right).\label{eq:I3}
\end{equation}

The normalisation follows from $(\sphlap+\partial_z)g=-2/\rho^3$ and $\int\partial_\rho(-2/\rho^3)\,\mathrm dS=16\pi^2$, where $g=16\pi^2G(-x)$. Since $H_3$ is singular we exclude the ball $\rho<\epsilon$. The contribution at infinity vanishes and Green's identity equates the integral in (\ref{eq:I3}) to $\mathcal F_\epsilon[H_3]$, where
\begin{equation}
 \mathcal F_\rho[H]=\frac{\rho^4}{8}\int_{-1}^1 q\!
 \left[-g(\sphlap H)_\rho+g_\rho\sphlap H+\frac{2H_\rho}{\rho^3}
          +\frac{6H}{\rho^4}+\mu_\theta g\sphlap H\right]\sphdiff \mu_\theta.\label{eq:flux}
\end{equation}
The normal points into the excluded ball. Since $\mathcal F_\rho[1]=1$, the finite part of the flux contains $K_3$ with unit coefficient. Also $\mathcal F_\rho[\ln\rho]=\ln\rho+5/6+o(1)$, which, with the logarithmic term in (\ref{eq:f3}), accounts for the subtraction in (\ref{eq:I3}). For $\rho^{-3}$, $C_1\rho^{-2}$, $\rho^{-1}$ and $C_1\rho^{-1}$ the finite parts are respectively $0$, $-1/10$, $1/4$ and $-3/20$. Matching gives their multipliers $1/4$, $-1/32$, $153/6400-3K_2/2$ and $9/128$. For example, the term in $1/r$ in $\Pi_0h_2$ gives the third of these since $R^2/r=R^3/\rho$. Both $C_1$ terms contribute despite their zero mean. The remaining harmonics give no finite part. Hence, by (\ref{eq:wall}),
\begin{equation}
 I_3=K_3+\frac56\,\frac{81}{640}-\frac38K_2-\frac{37}{25600},\qquad
 c_3=2I_3+\frac34K_2-\frac{67}{800}.\label{eq:c3}
\end{equation}
Thus we have eliminated $H_3$. As a check, the logarithm in (\ref{eq:f3}) and $H_{3L}=(9/40)H_1$ contribute $81/640$ and $27/640$ to the uniform part of $\psi_{3L}/(r^2q)$. Twice their sum gives $27/80$.

\subsection{The correction to the point force}
Replacing $S_3$ by $S$ and $81/640$ by $9/80$ in (\ref{eq:I3}) defines $I_2$. We have $I_2=K_2+3/320$ by (\ref{eq:flux}). With $u=(1-\mu_\theta)/2$ and $V(\xi)=\int_0^1e^{-t\xi}\sphdiff t$, (\ref{eq:green}) and (\ref{eq:sourceS}) give the radial density of $G(-x)S\sphdiff^5x$ as
\[
 F_S(\rho)=\frac{9}{16\rho}\int_0^1\!\int_0^1
 u(A+tB_0)\bigl[e^{-\rho u(1+t)}-e^{-\rho(1+ut)}\bigr]\sphdiff t\sphdiff u
\]
with respect to $\sphdiff\rho/\rho$, where $A,B_0$ are given in (\ref{eq:sourceAB}). The radial factors are $\rho^{-n}e^{-\lambda\rho}$, with $n=0,1,2$ and $\lambda=u(1+t)$ or $1+ut$. Their integrals have finite parts
\[
 \operatorname*{FP}_{s=0}\!\left[\lambda^{n-s}\rmGamma(s-n)\right]
 =\frac{(-\lambda)^n}{n!}\bigl(\mathsf H_n-\gamma_E-\ln\lambda\bigr),
 \qquad \mathsf H_n=\sum_{k=1}^{n}\frac1k,\quad \mathsf H_0=0.
\]
Here $\rmGamma$ is the gamma function and $\operatorname{FP}$ selects the constant Laurent coefficient. For the first rate the $u$ and $t$ moments separate. For the second, $v=ut$ reduces the logarithmic moments to integrals of $v^j\ln(1+v)$ on $[0,1]$. Summing the moments gives
\[
 I_2=\frac9{80}\gamma_E+\frac3{16}\ln 2-\frac{123}{800},\qquad
 K_2=I_2-\frac3{320}=\frac9{80}\gamma_E+\frac3{16}\ln 2-\frac{261}{1600}.
\]
This gives the $c_2$ of \citet{cbp} and \citet{oe}. With $\mathcal N$ denoting the contribution of $T$, we have $I_3=(3/4)I_2+\mathcal N$, whence
\begin{equation}
 \boxed{\displaystyle c_3=\frac94 K_2-\frac{223}{3200}+2\mathcal N.}\label{eq:main}
\end{equation}
With $F_T(\rho)=(\rho^4/8)\int_{-1}^1qV(\rho(1+\mu_\theta)/2)T\,\sphdiff\mu_\theta$ and $81/640-(3/4)(9/80)=27/640$, we have
\begin{equation}
 \mathcal N=\int_0^1\!\left(F_T+\frac{27}{640}\right)\,\frac{\sphdiff\rho}{\rho}
                  +\int_1^\infty\! F_T\,\frac{\sphdiff\rho}{\rho}. \label{eq:N}
\end{equation}

\section{Reduction of the matching integral}
\subsection{The vorticity of the second disturbance}
The part of the azimuthal vorticity due to $C$ is $-s\omega$, where $\omega=\sphlap C$. Putting $W=e^{-z/2}\omega$ gives $(\sphlap-1/4)W=e^{-z/2}S$. With $u=(1-\mu_\theta)/2$ and $\xi=\rho u$, (\ref{eq:B}) gives
\begin{align}
 e^{-z/2}S&=\frac{9e^{-\rho/2}}{16\rho^4}\int_0^1(A+tB_0)e^{-\rho ut}\sphdiff t,\label{eq:sourceS}\\
 A&=2\mu_\theta\left[2+\frac{6}{\rho}+\left(1+\frac{2}{\rho}\right)\xi\right]-\frac{q(\rho+2)}{2},\qquad B_0=-q(\rho+3).\label{eq:sourceAB}
\end{align}
Since $q|\sphdiff\mu_\theta|=8u(1-u)\sphdiff u$, projection requires only moments of $u^it^k$ with $i>k$ and $k=0,1$. Putting $v=ut$ gives
\begin{equation}
 \int_0^1\!\int_0^1u^it^ke^{-\rho ut}\sphdiff t\sphdiff u
 =\frac{E_k-E_i}{i-k},\quad
 E_i=\frac{i!}{\rho^{i+1}}\left(1-e^{-\rho}\sum_{n=0}^i\frac{\rho^n}{n!}\right).
 \label{eq:moment}
\end{equation}
It follows that every $s_j=\sphproj_j(e^{-z/2}S)$ is elementary.

Put $\alpha_j(x)=x^{-3/2}I_{j+3/2}(x/2)$ and $\beta_j(x)=x^{-3/2}K_{j+3/2}(x/2)$. Their Wronskian is $-x^{-4}$. With $x_< =\min(\rho,x)$ and $x_>=\max(\rho,x)$, inversion of the screened and ordinary radial Laplacians gives
\begin{align}
 W_j(\rho)&=-\int_0^\infty x^4\alpha_j(x_<)\beta_j(x_>)s_j(x)\sphdiff x,\label{eq:W}\\
 \sphproj_j C(\rho)&=-\frac1{2j+3}\int_0^\infty
 x^4\frac{x_<^j}{x_>^{j+3}}\sphproj_j\!\left[e^{x\mu_\theta/2}\sum_{n\ge0}W_n(x)C_n(\mu_\theta)\right]\sphdiff x.\label{eq:C}
\end{align}
Only one harmonic contributes to the drag, yet $e^{x\mu_\theta/2}$ in (\ref{eq:C}) couples every mode of $W$ to the mean of $C$. The half-integer Bessel functions in (\ref{eq:W}) give primitives in terms of elementary functions and $\mathrm{Ei}$, agreeing with direct quadrature for $W_0(1)$ and $W_0(2)$ to seven decimal places.

\subsection{Second application of Green's identity}
We could now recover $C$ from (\ref{eq:C}). We need not do so, since $C$ enters (\ref{eq:N}) only under the integral sign. Write $w=\sphlap H_1$, $\boldsymbol v_1=(2H_1+sH_{1,s},-sH_{1,z})$ and put
\begin{align}
 A_*&=-\boldsymbol v_1\cdot\nabla g+2g H_{1,z},\\
 D_*&=-2g w_z+s(g_z w_s-g_s w_z),\qquad \sphlap P=D_* .
\end{align}
Integration by parts in $gT$ leaves $A_*\omega+D_*C$ in the volume. We choose $P$ to be the Newtonian potential of $D_*$, with kernel $-1/(8\pi^2|x-y|^3)$ and spherical principal value at the origin. Since $\sphlap$ is self-adjoint, Green's identity replaces $C\sphlap P$ by $P\sphlap C=P\omega$ under the integral. The weight $A_*+P$ of $\omega$ is thus determined entirely by the first disturbance and its reflection. With $v_{1r}=2\mu_\theta H_1-qH_{1,\mu_\theta}$ the combined surface term is
\begin{equation}
 -\frac{\epsilon^4}{8}\int_{-1}^1 q
   \left[g(v_{1r}\omega+Cq w_{\mu_\theta})+C P_\rho-P C_\rho\right]_{\rho=\epsilon}\sphdiff \mu_\theta 
 =-\frac{81}{640\epsilon}+\frac{387}{5120}+o(1).\label{eq:nsurf}
\end{equation}
The pole cancels that of the volume integral, leaving $387/5120$ from the surface. Here the singular part of $P$ is $-9\mu_\theta/(4\rho^3)+(-\mu_\theta^2+12\mu_\theta -7)/(32\rho^2)$, with no term in $1/\rho$, by $\sphlap(\rho^k C_j)=[k(k+3)-j(j+3)]\rho^{k-2}C_j$.

\subsection{Evaluation of the outer-flow integral}
Put $\mathcal D(\rho)=(\rho^5/8)\int_{-1}^1q(A_*+P)\omega\sphdiff\mu_\theta$. Its first three terms are $81/(640\rho)-27/640-1807\rho/35840$. With $E=e^{-\rho}[81/(640\rho)+27/320]$, integration by parts gives $-81/640+(27/640)\gamma_E$ for the finite part of $\int_\epsilon^\infty E\sphdiff\rho/\rho$. Since $\mathcal D-E=-1051\rho/35840+o(\rho)$, a further subtraction makes the integrand vanish at the origin. On allowing for its integral and the surface term (\ref{eq:nsurf}), we obtain from (\ref{eq:main})
\begin{align}
 \boxed{\displaystyle c_3=-\frac{669}{1120}+\frac{27}{64}\ln 2+\frac{27}{80}\gamma_E+2\Gamma,}
 \label{eq:compact}\\
 \Gamma=\int_0^\infty\!\left[\mathcal D(\rho)-e^{-\rho}
 \left(\frac{81}{640\rho}+\frac{27}{320}-\frac{1051}{35840}\rho\right)\right]\frac{\sphdiff\rho}{\rho}.
 \label{eq:single}
\end{align}
All three subtractions follow from the local expansion. The value of the integral, however, depends on the distribution of vorticity throughout the outer region. In Fourier space both $\omega$ and $P$ can be eliminated in favour of their sources. The evaluation outlined in appendix~\ref{app:eval} gives
\begin{equation}
\begin{aligned}
 \Gamma={}&\frac{3804679}{22937600}-\frac{1709637}{18350080}\ln2
 -\frac{251223}{10485760}\ln3+\frac{1967\pi^2}{1572864}\\
 &+\frac{166262\Li_2(-1/2)-69463\ln^2 2}{2^{23}}
 +\frac{27}{2^{21}}\big(2407\mathcal A+1084\mathcal B+10240\mathcal C\big),
\end{aligned}\label{eq:gamma}
\end{equation}
where $\mathcal A,\mathcal B,\mathcal C$ are finite combinations of logarithms and classical polylogarithms, specified in the appendix. Thus
\begin{equation}
 \Gamma=0.000428826253743633\ldots,\qquad c_3=-0.109232022360947\ldots .
 \label{eq:exactnum}
\end{equation}

\section{Independent checks on the drag}
We first evaluate (\ref{eq:I3}) directly. For its radial density $F$ with respect to $\sphdiff\rho/\rho$, put $Y=C-9\mu_\theta/(32\rho)$, $v=\rho^2\sphlap Y$, $\tau=\ln\rho$ and $\lambda_j=j(j+3)$. Then
\begin{align}
 (\partial_\tau^2+3\partial_\tau-\lambda_j)Y_j&=v_j,\\
 (\partial_\tau^2-\partial_\tau-2-\lambda_j)v_j
   -\rho\sphproj_j[\mu_\theta (v_\tau-2v)+qv_{\mu_\theta}]&=\sphproj_j[\rho^4(S-\mathcal L(9\mu_\theta/(32\rho)))] .
\end{align}
We impose $C=\sphlap C=0$ at $\rho=b$ and vary $b$. At the inner boundary $\rho=\epsilon$ we use
\begin{align}
 v={}&\frac{27}{80}+\frac3{32}C_1-\frac{43}{320}C_2\\
 &+\rho\left(-\frac{27}{160}+\frac{19}{224}C_1+\frac9{320}C_2-\frac{201}{11200}C_3\right)
       +O(\rho^2|\ln\rho|). \nonumber
\end{align}
These data fix $\partial_\tau Y_0$, $(\partial_\tau-1)Y_1$ and $Y_j$ for $j\ge2$ to this order, leaving the regular homogeneous amplitudes free. For a finite constant $b_0$ the density is
\begin{equation}
 F(\rho)=-\frac{81}{640}+\rho\left(\frac{783}{22400}\ln\rho+b_0\right)
                   +O(\rho^2(1+|\ln\rho|^2)).\label{eq:end}
\end{equation}
The inner-cutoff correction is $F(\epsilon)+81/640-(783/22400)\epsilon$ to this accuracy, independently of $b_0$.

For the first calculation in table~\ref{tab:val} we use 11-point differences on a grid uniform in $\ln\rho+\rho/32$, Gauss--Jacobi projection and Simpson's rule.

Alternatively, we substitute $H_2=(3/8)H_1+G*S$ in (\ref{eq:I3}). Transferring derivatives gives the integrand $H_2(\sphlap A_*+D_*)/(16\pi^2)$ and surface term $-27/(320\epsilon)+81/1280+o(1)$. We pair opposite source directions and subtract $9\mu_\theta/(32\rho)$ before quadrature. This convolution also gives $c_2$ to thirteen decimal places.

\begin{table}
\centering
\begin{tabular}{lrrrrr}
Method & $\epsilon$ & $b$ & Radial nodes & Angular order & $c_3$\\
\hline
Outer equations & $10^{-5}$ & 320  & 951  & 52 & $-0.109231886$\\
                & $10^{-5}$ & 640  & 1201 & 72 & $-0.109232003$\\
                & $10^{-5}$ & 1280 & 1601 & 96 & $-0.109232020$\\
Convolution     & 0.002 & 150 & 9 per panel  & 18 & $-0.109222018$\\
                & 0.002 & 150 & 12 per panel & 24 & $-0.109228454$\\
                & 0.003 & 180 & 16 per panel & 32 & $-0.109230413$\\
\end{tabular}
\caption{Evaluation by the outer equations and by convolution (source cutoff 2500). Angular order counts retained modes in the former and quadrature nodes per angular variable in the latter.}\label{tab:val}
\end{table}

For (\ref{eq:single}) we solve for $Z=\rho^3P$ with the inner data from (\ref{eq:nsurf}) and $\partial_\tau Z_j+jZ_j=0$ at $b$. At $\epsilon=10^{-5}$, both $b=640$ and $1280$ give $\Gamma=0.00042883$, in agreement with (\ref{eq:exactnum}).

\begin{figure}
\centering
\includegraphics[width=\linewidth]{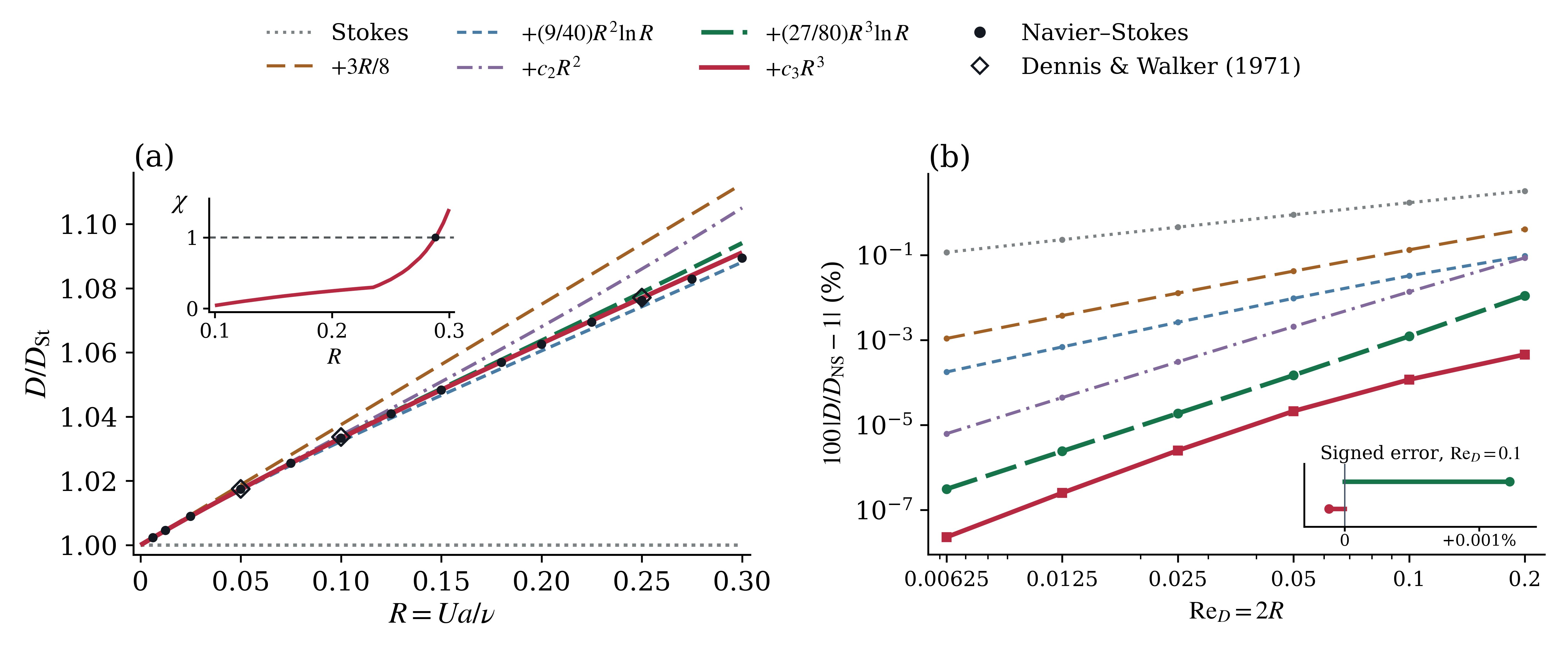}
\caption{Successive sums of (\ref{eq:drag}). ($a$) Drag in Stokes units against $R=Ua/\nu$. Circles denote Navier--Stokes results and diamonds those of \citet[table~4]{dw}. The inset shows the ratio $\chi$ of the absolute error of the cubic sum to the least absolute error among all shorter sums. The dot marks equality at $R\simeq0.2883$. ($b$) Absolute percentage errors against $\mathrm{Re}_D=2R$. The inset gives the signed errors at $\mathrm{Re}_D=0.1$ before (green) and after (red) inclusion of $c_3R^3$.}
\label{fig:dragseries}
\end{figure}
To check the drag at finite $R$, put $v=r^2\sphlap h$ and $\tau=\ln r$ in (\ref{eq:inner}). Then
\begin{equation}
 (\partial_\tau^2-\partial_\tau-2-\lambda_j)v_j
 =Rr\,\sphproj_j[(2\mu_\theta h-qh_{\mu_\theta})(v_\tau-2v)+q(2h+h_\tau)v_{\mu_\theta}].
\end{equation}
We subtract the Oseenlet and potential dipole, impose no slip on the total field and treat uniform convection implicitly. At $Rr=b$ we prescribe $h=1/2+dRH_1+1/(4r^3)$ and the corresponding $v$, updating $d$ from (\ref{eq:traction}) as we iterate. To isolate $c_3$ we form
\begin{equation}
 \mathcal Q_b(R)=\frac{1}{R^3}\left(d-1-\frac{3R}{8}-\frac{9}{40}R^2\ln R-c_2R^2\right)
                       -\frac{27}{80}\ln R .
\end{equation}
The outer boundary omits an $O(R^2)$ disturbance. The resulting $1/R$ bias in $\mathcal Q_b$ cancels in $Z_b(R)=2\mathcal Q_b(R)-\mathcal Q_b(R/2)$.

Fitting $Z_b$ to $1,R\ln^2 R,R\ln R,R$ gives intercepts from $-0.10930$ to $-0.10924$ as $b$ and the fitting interval vary, within $10^{-4}$ of (\ref{eq:compact}). At $b=320$ and $R=1/1280$, $(d_\tau-2d/3+13R^2/2400)/R^3=0.004313$ compared with $83/19200\simeq0.004323$ in (\ref{eq:split}). At $2R=0.1$ our $d=1.017396$ differs from the $1.01750$ of \citet[table~4]{dw} by more than $|c_3R^3|=1.37\times10^{-5}$.

Let $S_j$ be the sum of the first $j$ terms in (\ref{eq:drag}) and $e_j=|S_j-d_{\rm NS}|$, where $d_{\rm NS}$ is the computed drag. The inset in figure~\ref{fig:dragseries}($a$) shows $\chi=e_6/\min_{1\le j<6}e_j$. The first crossing of unity occurs at $R\simeq0.2883$, where the cubic sum and that of \citet{pp} lie on opposite sides of $d_{\rm NS}$ at equal distances. We bracket the crossing between $R=0.28828$ and $0.28830$ on both grids, with 630 and 800 radial nodes, 56 and 66 modes and $b=400$ and 640, respectively. The corresponding limit for $S_5$ is $R\simeq0.2350$, so that the range increases by nearly $23\%$. At $R=0.30$ we still have $e_6<e_5$, but now $e_3<e_6$. At $R=0.05$ the negative cubic term reduces the error by a factor of $10.5$ (figure~\ref{fig:dragseries}($b$)).

\section{Conclusions}
Using the method of matched asymptotic expansions, we have obtained analytically the expression for the coefficient with $R^3$ in the expansion of the drag on a sphere, relative to the Stokes force, at small Reynolds numbers, which was left undetermined since \cite{cbp}:
\[
 c_3=-\frac{669}{1120}+\frac{27}{64}\ln2+\frac{27}{80}\gamma_E+2\Gamma
     =-0.109232022360947\ldots .
\]
Although the drag is exerted at the surface, this coefficient depends on the mutual convection of vorticity by the first two Oseen disturbances throughout the fluid, including the wake. Of the third disturbance we need only the uniform stream to which the inner flow must be matched. The adjoint fundamental solution gives the weight with which each element of fluid contributes to this stream. A second use of Green's identity leaves a weighted integral of the second-order vorticity. Its finite remainder $\Gamma=4.28826253743\ldots\times10^{-4}$ admits an explicit evaluation in classical polylogarithms. Full expression is given in Appendix.

At order $R^4$ the correction is $\Delta d_4(R)=R^4[c_{4,2}(\ln R)^2+c_{4,1}\ln R+c_{4,0}]$. Given $K_2$, local matching fixes both logarithmic coefficients. The constant $c_{4,0}$ remains undetermined, for it requires the third Oseen disturbance throughout the outer region.

\begin{bmhead}[Author Declarations. Use of artificial intelligence.]
The author used GPT-6.2/6.3 Astra (OpenAI) to assist with the asymptotic derivations, symbolic and numerical calculations, preparation of the figures, and drafting and revision of the manuscript. The author has verified every step of the derivation and takes full responsibility for its contents.
\end{bmhead}
\begin{bmhead}[Acknowledgements.]
The author is grateful to J.R. Anthony Pearson and Alexander N. Osiptsov for many illuminating discussions on the method of matched asymptotic expansions over the past two decades.
\end{bmhead}
\begin{bmhead}[Funding.]
This work received no funding.
\end{bmhead}
\begin{bmhead}[Declaration of Interests.]
The author reports no conflict of interest.
\end{bmhead}
\input{appendix}

\end{document}

%% file: appendix.tex
\appendix
\section{Analytical evaluation of the outer-flow integral}\label{app:eval}
The following gives an explicit finite expression for each constant in (\ref{eq:gamma}). We first indicate how the three constants arise. Details of the Fourier reduction and the treatment of the end points are given in the supplementary material.

Write $\widehat f=(8\pi^2)^{-1}\int_{\mathbb R^5} f(x)e^{-\mathrm i k\cdot x}\sphdiff^5x$, $K=|k|$, $X=K^2$, $Y=\mathrm i k_5$. Then $\widehat\omega=-\widehat S/(X+Y)$ and $\widehat P=-\widehat D_*/X$. Parseval's identity for the finite parts gives
\begin{equation}
 \Gamma=\frac{3319}{35840}+
 \frac1{4\pi}\operatorname{FP}_{L\to\infty}\int_0^L K^4\!\int_{-1}^1
 (1-\eta^2)\widehat\omega(k)\widehat{(A_*+P)}(-k)\sphdiff\eta\sphdiff K,\qquad \eta=k_5/K .
 \label{eq:parseval}
\end{equation}
Here $\operatorname{FP}$ retains the constant independent of $\ln L$. In changing cut-offs the logarithmic coefficient $-27/640$ contributes $-(27/640)(\gamma_E-3/2)$ to the spectral finite part relative to the spatial one. Together with the subtractions in (\ref{eq:single}) this gives $81/640-81/1280+1051/35840=3319/35840$.

To exhibit the factors in (\ref{eq:parseval}) put $h=1/2$, $v_j=X+2jY-j^2$. With local notation define
\begin{align*}
 U_a(v)&=\frac{\arctan(\sqrt v/a)}{\sqrt v},\qquad
 G_a(v)=\frac{(v+a^2)U_a(v)-a}{2v},\\
 T(v,Y)&=\frac{(4v+1)(48v^2-8vY+6Y-3)U_h(v)}{128v^2}
 -\frac{48v^2+8vY-8v+6Y-3}{64v^2}.
\end{align*}
Here $U_a$ is continued from $v>0$ in $\operatorname{Re}v>-a^2$. Transforming the sources, with the spherical principal value at the origin, gives
\begin{align*}
 \frac{16}{9}\widehat S(k)&=\underbrace{T(v_h,Y)-3/2}_{S_h}
 +\underbrace{(1-Y-3v_1)G_1(v_1)}_{S_1},\\
 -\frac{4X}{3}\widehat{(A_*+P)}(-k)&=
 \underbrace{-T(v_{-h},-Y)+2XG_h(v_{-h})}_{B_{-h}}
 +\underbrace{(-X/2+Y+1/2)U_1(X)}_{B_0}
 +\underbrace{2XG_h(v_h)}_{B_h}.
\end{align*}
Each product $S_a B_b$ gives the integrand $(1-\eta^2)XS_a B_b/(X+Y)$ with factor $27/(256\pi)$. In variables $X,Y$, integration at fixed $X+2bY$ reduces each integral to the boundary of the strip $0<K<L$, $-1<\eta<1$. Retaining both end contributions and integrating by parts leaves three integrals of logarithms. In each case the denominator arising from partial fractions is $(F-G)/2$, where $F$ and $G$ are the products in (\ref{eq:Mabc}). In local notation put
\begin{align}
 M_{ij}&=\int_0^\infty\!\!\int_0^\infty \frac{\ln(F/G)}{F-G}\sphdiff x\sphdiff y,\quad
 (\mathcal A,\mathcal B,\mathcal C)=(-M_{10}/2,-M_{00}/4,-M_{11}/4),\label{eq:Mabc}\\
 F&=(x+2)(y+1+i)(x+y+j),\qquad G=(x+i)(y+j)(x+y+3).\nonumber
\end{align}
With $u=2-i$, $v=1+i-j$, the difference $F-G=vx(x+2)+u(y+j)(y+1)$ is positive in the interior, as is the integrand. To evaluate the integral put $s=x+y+j$, $t=x/s$ and
\begin{align*}
 P&=u(1-t)^2+vt^2,\quad L=2vt+(1-j)u(1-t),\quad
 (a_1,a_2,a_3,a_4)=(2/t,i/t,v/(1-t),3-j),\\
 W_k&=\frac{j+(1-t)a_k}{jP+(1-t)L},\qquad Z_k=1-PW_k,\qquad
 \Psi(t)=\sum_{k=1}^4(-1)^k\Li_2(Z_k).
\end{align*}
The Jacobian is $s$, the lower limit of $s$ is $j/(1-t)$ and $F-G=s(Ps+L)$. The ratio $F/G$ is $(s+a_1)(s+a_3)/[(s+a_2)(s+a_4)]$. On putting $\xi=L/(Ps+L)$, the common factor $L/(P\xi)$ in each $s+a_k$ cancels. Integration of the remaining logarithms with measure $\sphdiff\xi/\xi$ gives $M_{ij}=\int_0^1\Psi(t)\sphdiff t/P$. The identity $Z_1Z_3=Z_2Z_4$ cancels $\ln P$ in $\Psi'$. Write $\nu_r(f)$ for the multiplicity of a zero of $f$ at $r$, negative for a pole, and zero otherwise. With $w_{kr}=\lim_{t\to r}W_k(t)/(t-r)^{\nu_r(W_k)}$ put
\[
 (d_r,b_{rm})=\sum_k(-1)^{k+1}\nu_r(Z_k)\big(\ln|w_{kr}|,\nu_m(W_k)\big).
\]
Here $r,m$ run over the finite zeros and poles of $Z_k,W_k$, respectively. Omit $Z_k\equiv1$ in these coefficients only. Differentiating the dilogarithms and factoring $W_k$ about $r$ now gives
\[
 \Psi'(t)=\sum_r\frac{1}{t-r}\left[d_r+b_{rr}\ln|t-r|+
  \sum_{m\ne r}b_{rm}\ln\!\left(\frac{t-m}{r-m}\right)\right].
\]
Put $z=(u+\mathrm i\sqrt{uv})/(u+v)$ and $\tau=1/2$. Since $\operatorname{Im}(t-z)^{-1}=\sqrt{uv}/P$, a primitive of $1/P$ vanishing at $e$ is $\operatorname{Im}\Log((t-z)/(e-z))/\sqrt{uv}$. Integration by parts on the two intervals joining $e=0,1$ to $\tau$ gives
\begin{equation}
 M_{ij}=\frac{1}{\sqrt{uv}}\left\{\frac{\pi}{2}\Psi(\tau)-
 \operatorname{Im}\sum_{e=0,1}(1-2e)[Q_e(t)]_e^\tau\right\}.\label{eq:closedM}
\end{equation}
For each $r$ set $x=(t-z)/(r-z)$, $c=\Log((r-z)/(e-z))$, $\delta=\ln|t-r|$ and $D=\Li_2(1-x)$. For $m\ne r$ set $y=(t-m)/(r-m)$ and $b=(r-m)/(r-z)$. Then
\begin{align*}
 Q_e(t)&=\sum_r\bigg\{d_r(c\delta-D)+b_{rr}\big[\Li_3(1-x)-\delta D+c\delta^2/2\big]
 +\sum_{m\ne r}b_{rm}\big[J-c\Li_2(1-y)\big]\bigg\},\\
 2J&=H_1(x)+H_1(y)+H_b(x/y)-H_1(x/y),\\
 H_b(p)&=\Log^2p\,\Log(1-p/b)+2\Log p\,\Li_2(p/b)-2\Li_3(p/b).
\end{align*}
Indeed $H_b'(p)=\Log^2 p/(p-b)$ and $Q_e'=\Log((t-z)/(e-z))\Psi'$. We use $\Li_n(p)=\sum_{l\ge1}p^l/l^n$ continued on the principal branch, taking the lower bank of the cut for real $p/b>1$ throughout $H_b$. Use $H_1(0)=0$, $H_1(1)=-2\zeta(3)$ and continuous limits at $t=r$. For $0<r<1$ both $d_r$ and $b_{rr}$ vanish. At $r=e=t$, $c=0$ and the terms containing $\delta$ have zero limit. At $y=0$ the last difference in $2J$ is $(k^3+\pi^2 k)/3$ with $k=\Log(-x/b)-\Log x$. The three values are
$(\mathcal A,\mathcal B,\mathcal C)\simeq(-0.880775420146,-0.831379475708,-0.266402184083)$.

%% file: main.bbl
\begin{thebibliography}{}
\bibitem[Barenblatt(1996)]{bb} {\sc Barenblatt, G. I.} 1996 \textit{Scaling, Self-Similarity, and Intermediate Asymptotics}. Cambridge University Press.
\bibitem[Chester \& Breach(1969)]{cbp} {\sc Chester, W. \& Breach, D. R.} 1969 On the flow past a sphere at low Reynolds number. With an appendix by I. Proudman. {\it J. Fluid Mech.} {\bf 37}, 751--760.
\bibitem[Dennis \& Walker(1971)]{dw} {\sc Dennis, S. C. R. \& Walker, J. D. A.} 1971 Calculation of the steady flow past a sphere at low and moderate Reynolds numbers. {\it J. Fluid Mech.} {\bf 48}, 771--789.
\bibitem[Fraenkel(1969)]{fraenkel} {\sc Fraenkel, L. E.} 1969 On the method of matched asymptotic expansions. Part I. A matching principle. {\it Proc. Camb. Phil. Soc.} {\bf 65}, 209--231.
\bibitem[Lo(1983)]{lo} {\sc Lo, L. L.} 1983 The meniscus on a needle -- a lesson in matching. {\it J. Fluid Mech.} {\bf 132}, 65--78.
\bibitem[Ockendon \& Evans(1972)]{oe} {\sc Ockendon, J. R. \& Evans, G. A.} 1972 The drag on a sphere in low Reynolds number flow. {\it J. Aerosol Sci.} {\bf 3}, 237--242.
\bibitem[Proudman \& Pearson(1957)]{pp} {\sc Proudman, I. \& Pearson, J. R. A.} 1957 Expansions at small Reynolds numbers for the flow past a sphere and a circular cylinder. {\it J. Fluid Mech.} {\bf 2}, 237--262.
\bibitem[Van Dyke(1975)]{vd} {\sc Van Dyke, M.} 1975 {\it Perturbation Methods in Fluid Mechanics}, annotated edn. Parabolic Press.
\bibitem[Veysey \& Goldenfeld(2007)]{vg} {\sc Veysey, J., II \& Goldenfeld, N.} 2007 Simple viscous flows: from boundary layers to the renormalization group. {\it Rev. Mod. Phys.} {\bf 79}, 883--927.
\end{thebibliography}
